*Original Article*

# AI-Driven ADAS in Software-Defined Vehicles: Architectures, Safety Assurance, and Lifecycle Challenges

Nitin Vishnoi[1], Rama Kiran Kumar Indrakanti[2], Dr. K V S R P Varma[3]
[1]DBA Candidate: ESGCI, USA 48307.
[2]ROSS UofM, Michigan, USA 48109.
[3]Senior Technical Architect, HCL America, NY, 14580.

***Abstract -*** *Advanced Driver Assistance Systems (ADAS) Advanced Driver Assistance Systems (ADAS) are rapidly evolving toward AI-driven, software-defined vehicle (SDV) architectures. Despite significant advances, ensuring robust safety, validation, cybersecurity, and driver trust remains a critical challenge. This paper presents a structured review of recent developments in ADAS, focusing on deep-learning-based perception, multimodal sensor fusion, centralized and zonal computing, and lifecycle-oriented safety governance. A qualitative review methodology is adopted, analyzing peer-reviewed literature, international standards, and industry reports published between 2018 and 2025. The results indicate a clear shift from rule-based systems to data-driven architectures using Bird’s-Eye View representations, transformer-based models, and over-the-air software updates. The study concludes that a holistic lifecycle approach integrating AI performance monitoring, SOTIF, cybersecurity, and human-centered design is essential for the safe and trustworthy deployment of ADAS in software-defined vehicles.*

## 1. Introduction

ADAS represent a critical transition technology between human-driven vehicles and higher levels of automation. Initially based on rule-based logic and distributed electronic control units, ADAS platforms have progressively shifted toward AI-centric, perception-driven systems enabled by high-performance automotive computing. Regulatory pressure, consumer safety demands, and advances in machine learning have accelerated this evolution. This paper reviews the technological, safety, and governance dimensions shaping modern ADAS development. Advanced Driver Assistance Systems (ADAS) are an imperative technological sector in the contemporary automotive engineering practices as the main interface to the gap between the traditional human-controlled automotive technologies and the next stage of automated driving technologies. The ADAS technologies are aimed at improving road safety, driving comfort, and traffic efficiency, by helping the driver to perform the perception, decision-making, and control of the vehicle processes. Contrary to the fully autonomous driving systems, ADAS is based on the premise that the human driver is to oversee the driving environment and to intervene when a need arises. Consequently, the ADAS development has to take into consideration the technical performance, human factors, safety assurance and regulation compliance simultaneously. The trend of minimizing road traffic deaths in the world has contributed greatly to the adoption of ADAS. Human error to traffic accident according to the international road safety agencies is the leading cause of traffic accidents with more than 90 percent of accidents happening in most regions [1]. ADAS operates directly to address frequent driver errors; namely, lack of attention, slow response and miscalculation through automatic emergency braking (AEB), lane departure warning (LDW), lane keeping assistance (LKA), adaptive cruise control (ACC), blind-spot detection and traffic sign recognition. ADAS has therefore changed to being a premium feature of the vehicle to a regulatory and consumer driven need in mass market vehicles [2]. Over the past years, the field of the ADAS has been transformed radically. Initial ADAS designs were highly dependent on the rule-based logic, few sensor data, and distributed electronic control unit (ECU) designs. Although they worked well in limited situations, such systems were not scalable, highly irregular with the environment, and complicated interactions among traffic. Compared to modern ADAS platforms, however, are becoming more data-driven, software-defined and computation-intensive, using the developments in artificial intelligence, sensor fusion, and high-performance automotive processors [3]. This development has presented both the new opportunities and at the same time highlighted underlying issues of safety, validation, cybersecurity and human-machine interaction .This paper will describe the evolution of ADAS Technologies. The development of ADAS can be generalized into three stages namely warning-based system, control-assist system and integrated perception-based systems. The earliest versions of ADAS functions were mainly aimed at warning the driver of an impending accident (one before a collision) e.g. forward collision warning and lane departure warning. These systems were based on primitive thresholds and heuristic rules, which had poor intervening powers [4]. Although they were effective in increasing awareness to drivers, their safety effects were limited by variability in the response of drivers.

The second phase added features of control-assist like adaptive cruise control, lane centering, and automated braking. The systems become actively involved in the control of vehicles, as well as it is, more necessary to integrate perception, decision-making and actuation layers. These functions were becoming more complex, which required more precise environment sensing, along with real-time processing being faster [5]. The recent stage of ADAS development is typified by perception-based integrated architectures. Deep learning is currently the paradigm of choice in the area of visual perception and allows to conduct powerful object detection, semantic segmentation, lane recognition, and the driven-space estimation in many different environments [6]. The use of multimodal sensor fusion, a fusion of camera, radar sensors, ultrasonic sensors and sometimes LiDAR, has become the norm to reduce the limitations of single sensors, as well as to enhance redundancy [7]. This change is an indication of a transformation of deterministic logic to probabilistic and learning-based systems that can cope with uncertainty and variability.

### *1.1. Existing trends in the ADAS Domain*

Recent ADAS architectures emphasize centralized and zonal computing within software-defined vehicles. AI accelerators enable real-time perception, sensor fusion, and decision-making. Deep neural networks, including convolutional and transformer-based models, dominate object detection, lane recognition, and scene understanding. BEV representations further enhance spatial consistency across complex traffic environments. The use of deep neural networks in the perception and prediction problems is one of the most prominent trends in the ADAS domain. Most of the current state-of-the art ADAS perception pipelines are now based on convolutional neural networks (CNNs) or transformer-based models that have achieved high performance in complex traffic scenarios in comparison to classic computer vision techniques [8]. Such models allow to comprehend the scenes better, such as to classify objects, estimate motion, and predict intent. The other significant trend is the Birds-Eye View (BEV) representations. BEV-perception converts multiple sensor signals into the common top-down spatial representation, diminishing downstream activities including route planning, collision danger detection and rule violation control [9]. The BEV strategies have proven to be more robust in dense urban condition where there is high occurrence of occlusions and intricate interactions.

The ADAS architecture is also moving to centralized and zonal computing designs. Rather than a large number of distributed ECUs, newer vehicles are using high-performance domain controllers that can run perception, fusion and decision-making workloads on a single platform [10].The architectural transformation makes software reuse possible, minimizes the wiring complexity, and allows deploying features in a scalable manner through over-the-air (OTA) updates. The OTA capability has evolved as a strategic enabler towards constant improvement to enable the manufacturers to optimize the use of ADAS after deployment through real world data [11]. Meanwhile, driver monitoring system (DMS) becomes one of the essential components of ADAS. Drivers can become complacent or unengaged and act in an unsafe manner as the capabilities of assistance get improved. DMS solutions based on vision track the attention levels of drivers, the direction of gaze, head posture, and even physical signs that indicate distraction or fatigue. DMS is mentioned by regulatory organizations and consumer safety organizations as a feature of advanced assistance and its importance in a safe human-machine collaboration is getting stronger. (See Fig. 1.) variability.

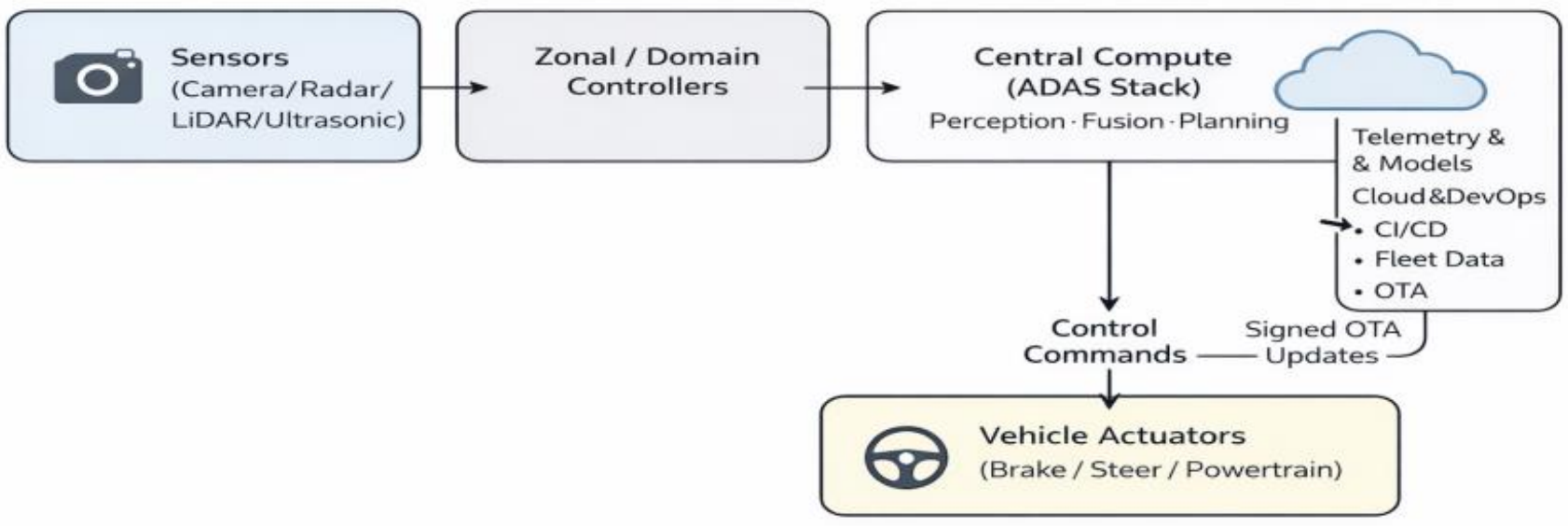

**Fig 1: Software-Defined Vehicle (SDV) ADAS Architecture with Centralized Compute, Zonal Control, and OTA Integration [12]**

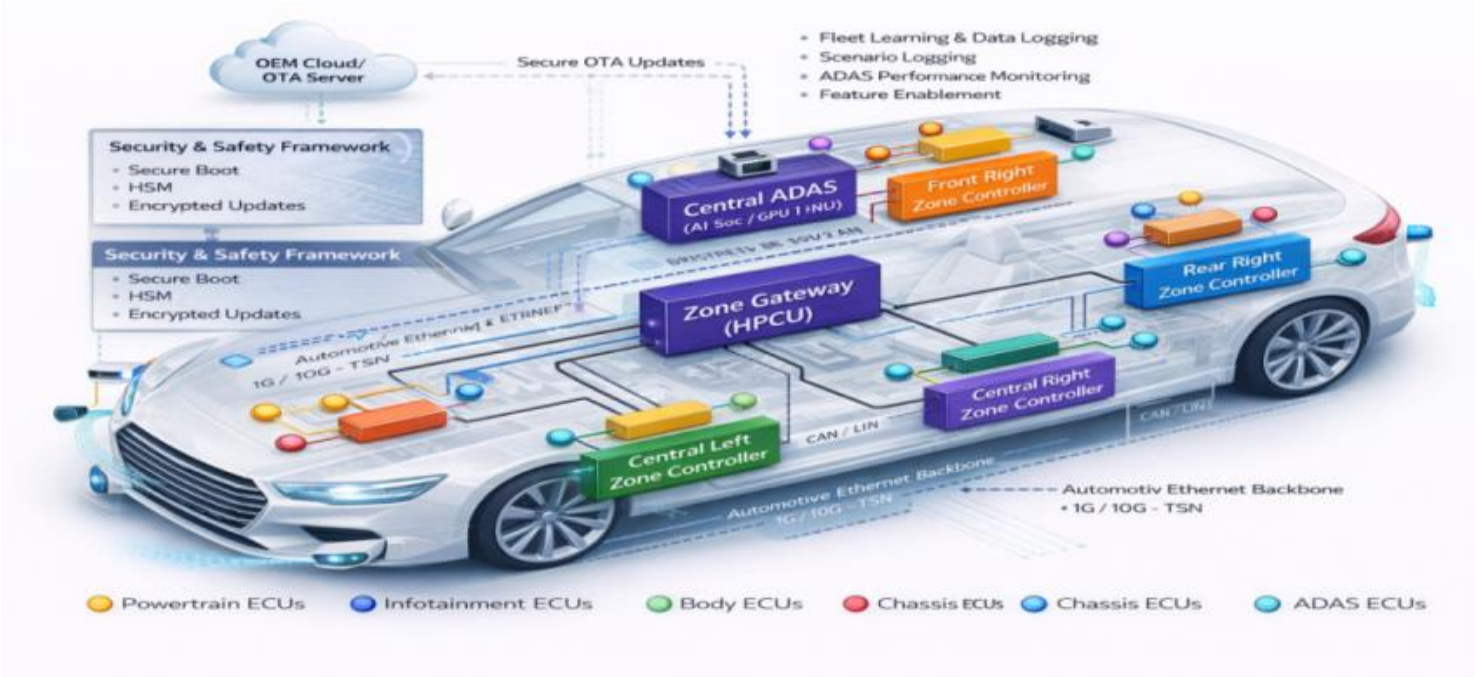

**Fig 2: Zonal Architecture: The Next Phase for Software-Defined Vehicles[13]**

Fig-2 is 3D illustration of an AI-driven ADAS architecture combining centralized high-performance computing with zonal control. Distributed perception sensors are locally aggregated by zone controllers and streamed over high-speed automotive Ethernet to a centralized ADAS compute platform, where AI/ML workloads such as sensor fusion, deep neural network–based perception, localization, and trajectory planning are executed. The zone gateway controls the flow of data and the coordination of systems across zones in a predictable way.

### *1.2. Safety and Regulatory Landscape*

The regulatory landscape of the region and safety problems may add to the threat which the company is facing The safety assurance is one of the key issues in the ADAS sphere. Conventional automotive functional safety strategies, which are informed by standards like the ISO 26262, aim to reduce the risks that are posed by random hardware failures as well as systematic software faults. Although necessary, these strategies cannot be sufficient to deal with hazards due to functional constraints of perception-based and decision-making-based algorithms, especially in machine-learning-based systems [14]. (See Fig. 4.)

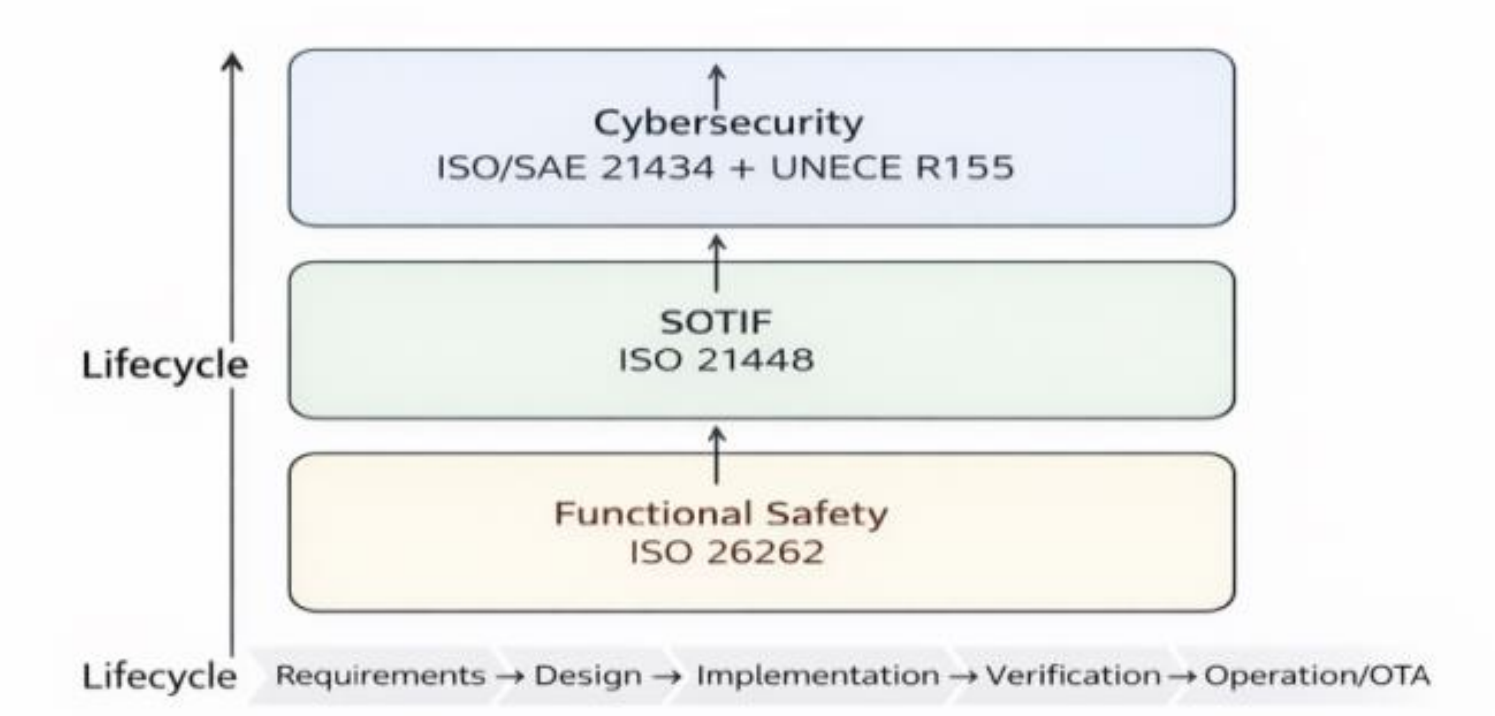

**Fig 3: Safety–SOTIF–Cybersecurity Governance Layers across the ADAS Lifecycle in a Software-Defined Vehicle Context**

In an effort to fill this gap, Safety of the Intended Functionality (SOTIF) formalized in ISO 21448 has become an important framework in the development of ADAS. SOTIF focuses on the threats posed by the lack of system performance, sensor constraints, ambivalent conditions, and predictable abuse [15]. As an illustration, the fact that it takes some inaccuracy in the perception in the case of rare light conditions or in the recognition of uncharacteristic objects to create an unsafe behavior can be not classified as a fault in the conventional meaning of the word. It takes a systematized identification of the scenarios, monitor the performance, and the repetition of the performance to manage such risks. Besides safety, cybersecurity is an issue of first priority. It is observed that modern ADAS systems are closely connected with vehicle connectivity, cloud, mobile applications and OTA infrastructure. This connectivity broadens the attack surface where there are possible avenues of malicious exploitation which can directly affect safety-critical functions. Cybersecurity regulations and standards in the automotive industry have developed the need to perform the complete threat analysis, risk mitigation, and ongoing monitoring of the vehicle lifecycle. Cybersecurity is directly related to software update control. OTA updates allow the fast application of the improvements based on ADAS, but they also provide vulnerabilities, such as the integrity of the software, its versioning, and the ability to rollback the rollout. The regulatory systems require controlled updating systems, traceability and. verification to ensure that safety is not compromised during software evolution [16]. These requirements significantly influence ADAS system architecture and operational practices.

### *1.3. Essential Technical and Human-Centric Problems*

The ADAS systems have sustained technical issues despite the high rate of technological advancement. Sensor functions are lower in bad weather like rain, fog, snow and glare and it is also complicated by occlusions and complicated road geometry.

The machine-learning-based models are especially prone to biasness in the datasets and long-tail cases, which are not adequately represented in the training data, and therefore, it is challenging to completely validate them [17]. There are also challenges of computational constraints. High level perception and fusion algorithms need a great amount of processing power; however, they have to run with very tight latency, energy, thermal constraints on automotive platforms. Finding a compromise between complexity and real-time performance is still a current research field and optimization problem [18]. The other significant challenge is human factors. A lack of fit in the expectation of the driver and the capabilities of a system can lead to misuse, overuse, or slack response. To make sure that the collaboration between the driver and ADAS is safe, designing user-friendly human-machines interfaces and efficient driver engagement principles is crucial [19]. These issues highlight the necessity of the holistic approach where technology, safety engineering, and behavioral factors are combined to achieve.

### *1.4. Contributions and Scope of this Article*

Considering the fact that the ADAS sphere evolves and gets more and more complicated, the analysis of both the existing trends and challenges should be conducted thoroughly. This paper seeks to present such an analysis through review of the recent scholarly literature, industry trends and policies. This work has given three contributions:

- To conduct a systematic review of the existing trends in technology which influence the ADAS field, perception architecture, sensor fusion, computing platform and driver monitoring systems.
- To determine and classify the significant issues concerning safety assurance, validation, cybersecurity, and human factors.
- To develop a systematic background of assessment of the development strategies of ADAS in the framework of regulatory compliance and real-world implementations.

The following parts develop this introduction by discussing literature on the topic and proving a methodology of trend and challenge evaluation, discussing results and implications, and providing recommendations and future research direction.

## 2. Literature Review

The field of Advance Driver Assistance System (ADAS) has evolved at an impressive pace within the past ten years, which could be attributed to the increased significance of the smart car technology in enhancing road safety and driving capabilities. The existing literature may be categorized into perception and sensor fusion, learning-based structures, driver monitoring and human factors, safety assurance frameworks, cybersecurity and software governance, and validation methodology. In this section, the main input in such fields is examined and areas of gaps that can lead to more research are identified.

**Table 1: Overview of Some of the Research Themes of ADAS in the Recent Literature**

| Focus Area | Key Techniques | Limitations |
| --- | --- | --- |
| Perception | CNNs, Transformers | Adverse weather sensitivity |
| Sensor Fusion | Camera–Radar–LiDAR | Cost, calibration |
| Driver Monitoring | Vision-based DMS | Privacy, false alerts |
| Safety | ISO 26262, SOTIF | Scenario completeness |

### *2.1. ADAS Perception and Sensor Technologies*

Perception has been well understood as the basis of ADAS functionality. This was preceded by the initial research on the monocular and stereo vision systems to detect lanes, identify vehicles and avoid obstacles [20]. Though the camera based perception provides high-resolution semantic data, it is vulnerable to change in illumination, weather, and occlusions. To overcome these drawbacks, radar based perception has been greatly researched on its strength in unfavorable conditions, especially in velocity estimation and long range detecting [21]. Multimodal sensor fusion is a universal trend as highlighted in the recent literature on the development of ADAS. Detection of objects with a combination of camera and radar data is more accurate, and it generates fewer false positives than unicameral-based strategies [22]. Certain works also introduce LiDAR to improve depth estimations and modelling the environment, especially in urban scenarios that are challenging to comprehend [23]. Even though LiDAR has not been widely used in mass-market ADAS yet because of its cost and implementation issues, studies have shown its usefulness in redundancy and safety-critical perception.

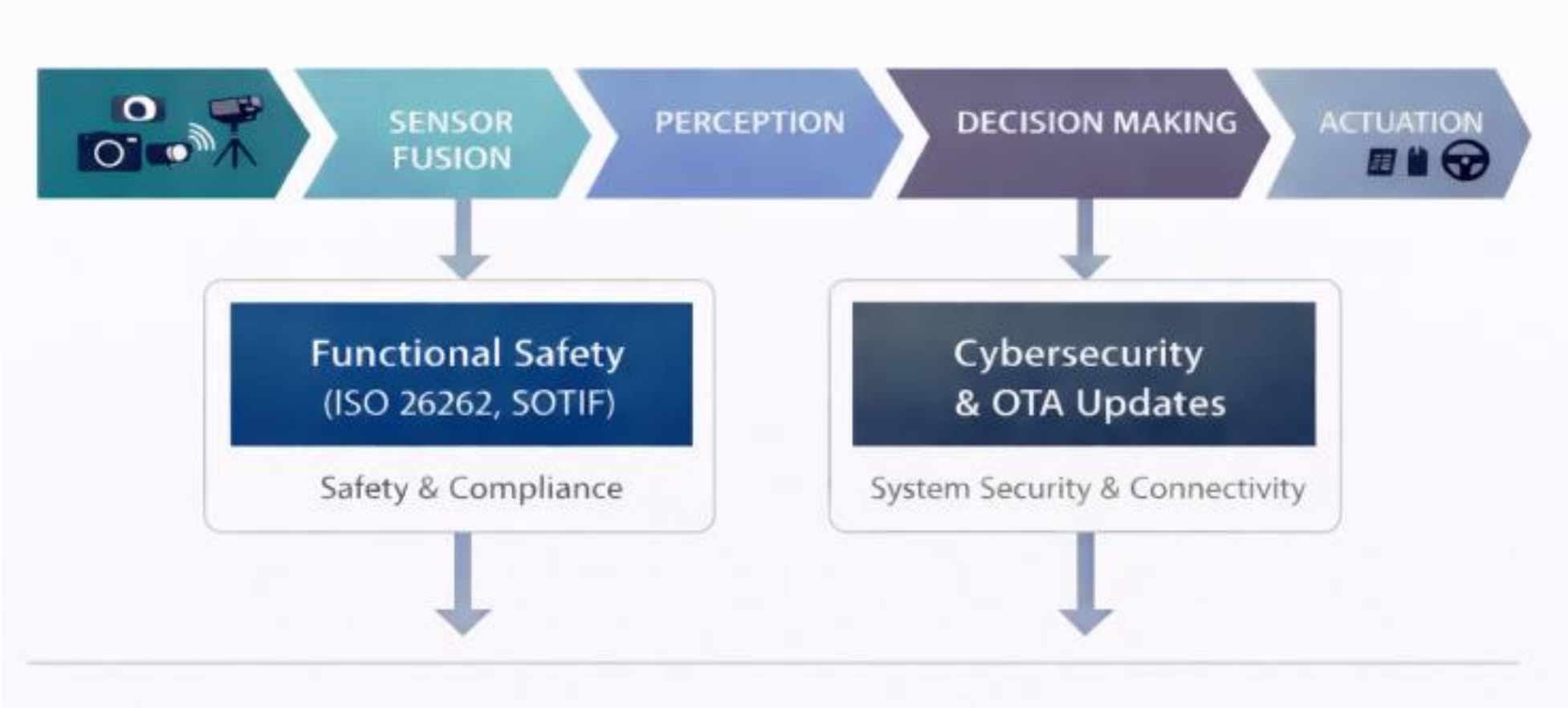

**Fig 4: High-Level ADAS Architecture and Lifecycle Governance in Software-Defined Vehicles**

### *2.2. Learning-Based Architectures and Deep Learning*

Deep learning has changed the perception pipeline and decision-making pipeline of ADAS radically. CNNs are popular in object detection, semantic segmentation, and traffic sign recognition and lane estimation [24]. The CNN-based approaches prove better than the conventional feature-based methods in various and unstructured driving conditions. Later works focus on transformer-based designs and attention models to capture long-range spatial and temporal interactions on driving scenes [25]. They enhance strength in high-density traffic and complicated interactions because these models pose the relationships among contextual elements of several agents. Also, the Bird-Eye View (BEV) representations have become a significant issue, which allows having a coherent spatial perception simplifying the downstream planning and risk evaluation [26]. Although learning-based methods have such strengths, they present explain ability, generalization, and dependency on dataset issues. Some authors note that neural networks are prone to long-tail conditions and distribution deviations and, to address this issue, strong training and validation methods are required.

### *2.3. Human Factors and Driver Monitoring Systems*

The Human factors have been a leading theme in the literature of ADAS especially in systems working at the SAE levels 1 and 2. It is always found that partial automation may cause over-trusting on the part of the driver, lack of vigilance and slower response times [27]. Due to this, driver monitoring systems (DMS) have gained great research attention. DMS solutions that are vision based employ in-cabin cameras to estimate the gaze, head pose, movement of eyelids, and facial expressions of the driver in order to determine the level of attention and fatigue [28]. Research indicates that a combination of DMS and ADAS control logic can greatly enhance safety because it provides an opportunity to alert or to disengage the system when the readiness of the driver is compromised in time [29]. Another significance of the human-machine interface design is also emphasized in literature that discusses the necessity of the proper transmission of system constraints and the need to retain a proper level of driver engagement [30].

### *2.4. Safety Assurance and SOTIF- Orientated Research*

The automotive systems study on traditional functional safety research is based on ISO 26262 that deals with hazards which are induced by random hardware failures and the systematic software faults. Nevertheless, the literature on ADAS-specific systems also starts to acknowledge that numerous safety hazards can be associated with functional inadequacies and not faults [31]. This has seen an increased scholarly and commercial focus on Safety of the Intended Functionality (SOTIF). SOTIF-oriented research also puts an emphasis on hazard identification through scenarios, performance-limiting analysis, and the constant improvement of the system based on the feedback of the data [32]. Scientists suggest systematic strategies to detect the unknown unsafe situations and eliminate them by improving the design, adding sensors, or restricting operations [33].

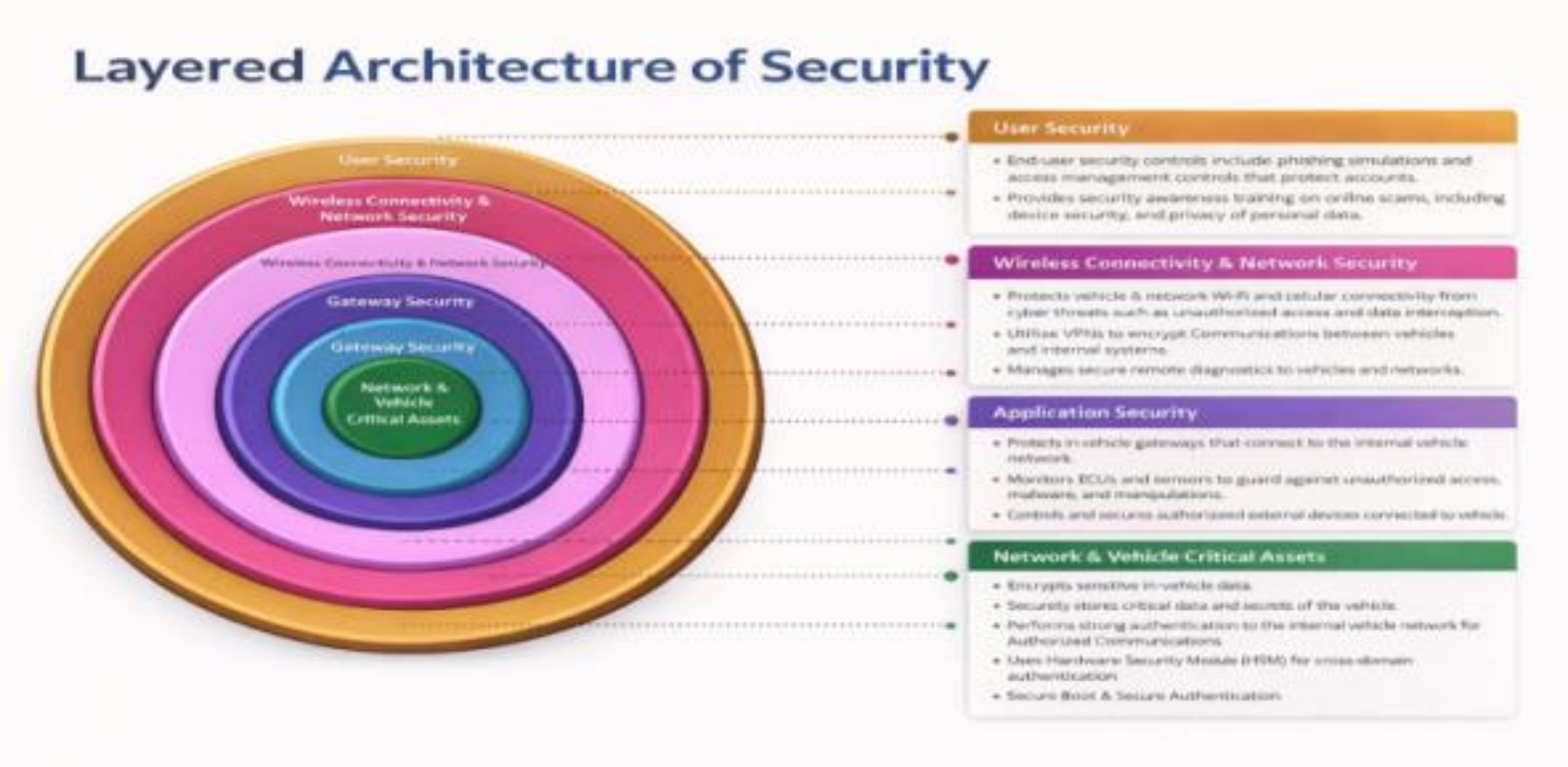

**Fig 5: Layered Architecture of Security [34]**

The layered security architecture protects ADAS and AI systems in vehicles by securing every level from user access to critical internal components. It ensures encrypted communication, secure application operation, and controlled data flow between external networks and internal systems. Gateway and network-level protections prevent unauthorized access to vehicle AI and sensor data.

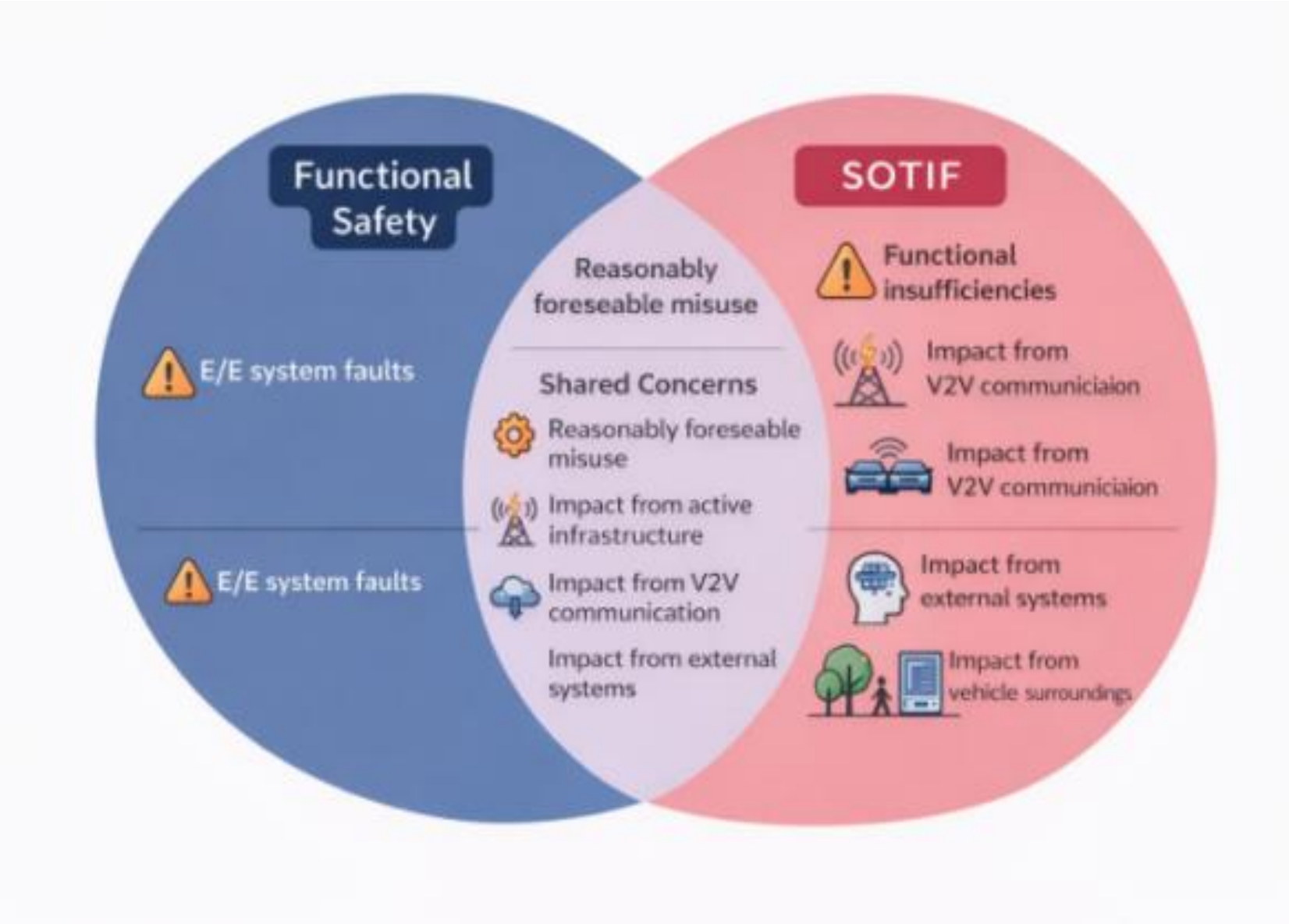

**Fig 6: Venn Diagram Illustrating the Relationship Between Functional Safety (ISO 26262) And SOTIF (ISO 21448) With Overlap In Areas Relevant To ADAS And AI Systems [35]**

Fig-6 illustrates the collaboration between SOTIF and functional safety in ensuring the safety of AI and ADAS systems in modern vehicles. Functional safety protocols are implemented to ensure the protection of individuals in the event of software or hardware failure. SOTIF addresses scenarios in which all appropriate measures are implemented, however the outcomes may still pose risks. For example, a system might not understand its surroundings. The middle overlap shows that both systems have problems that are the same, such as drivers using them wrong or the system acting in ways that were not expected. By combining the two methods, engineers can better protect today's cars, which are becoming more automated and smart, from real-world threats.

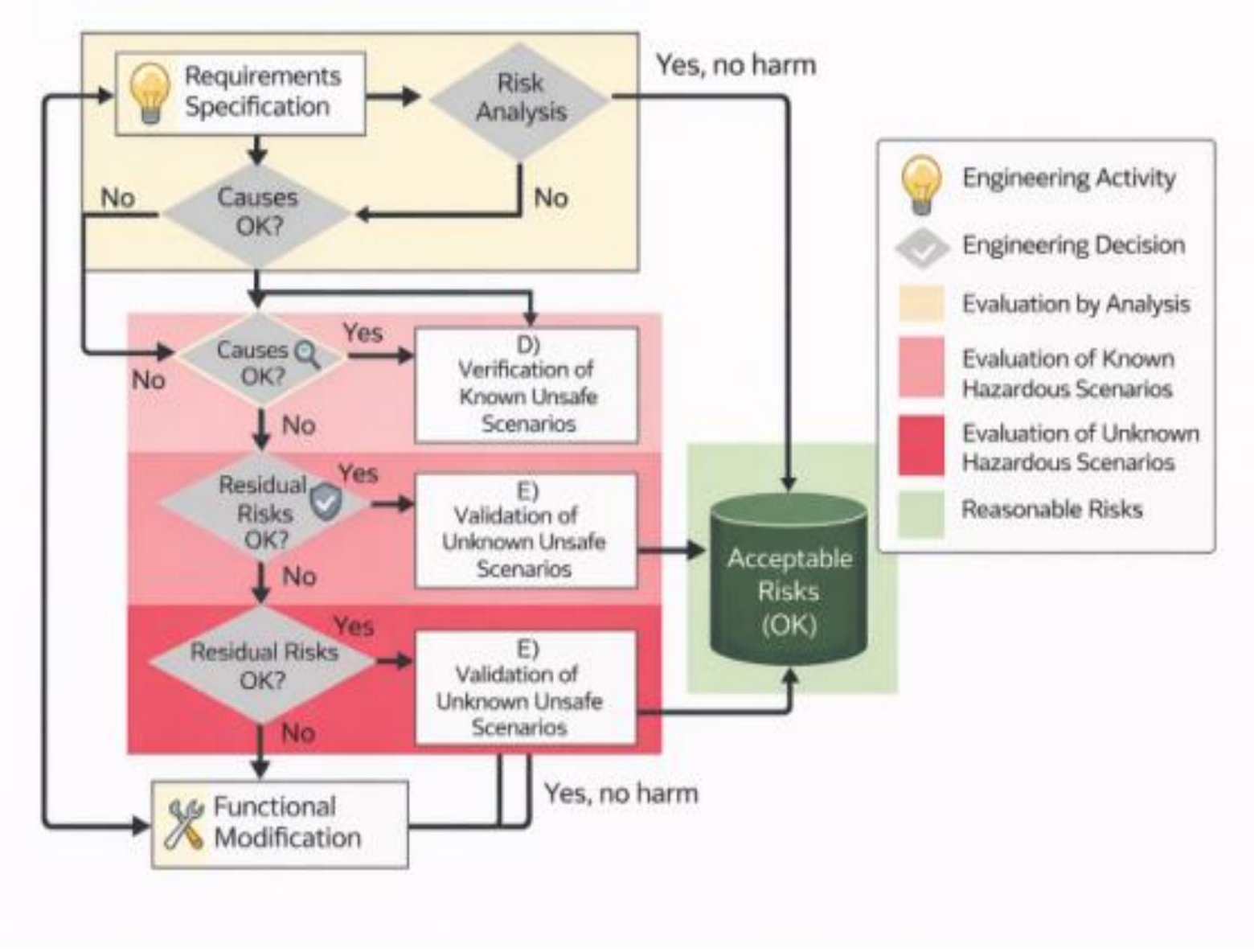

**Fig 7: SOTIF-ISO-21448 [36]**

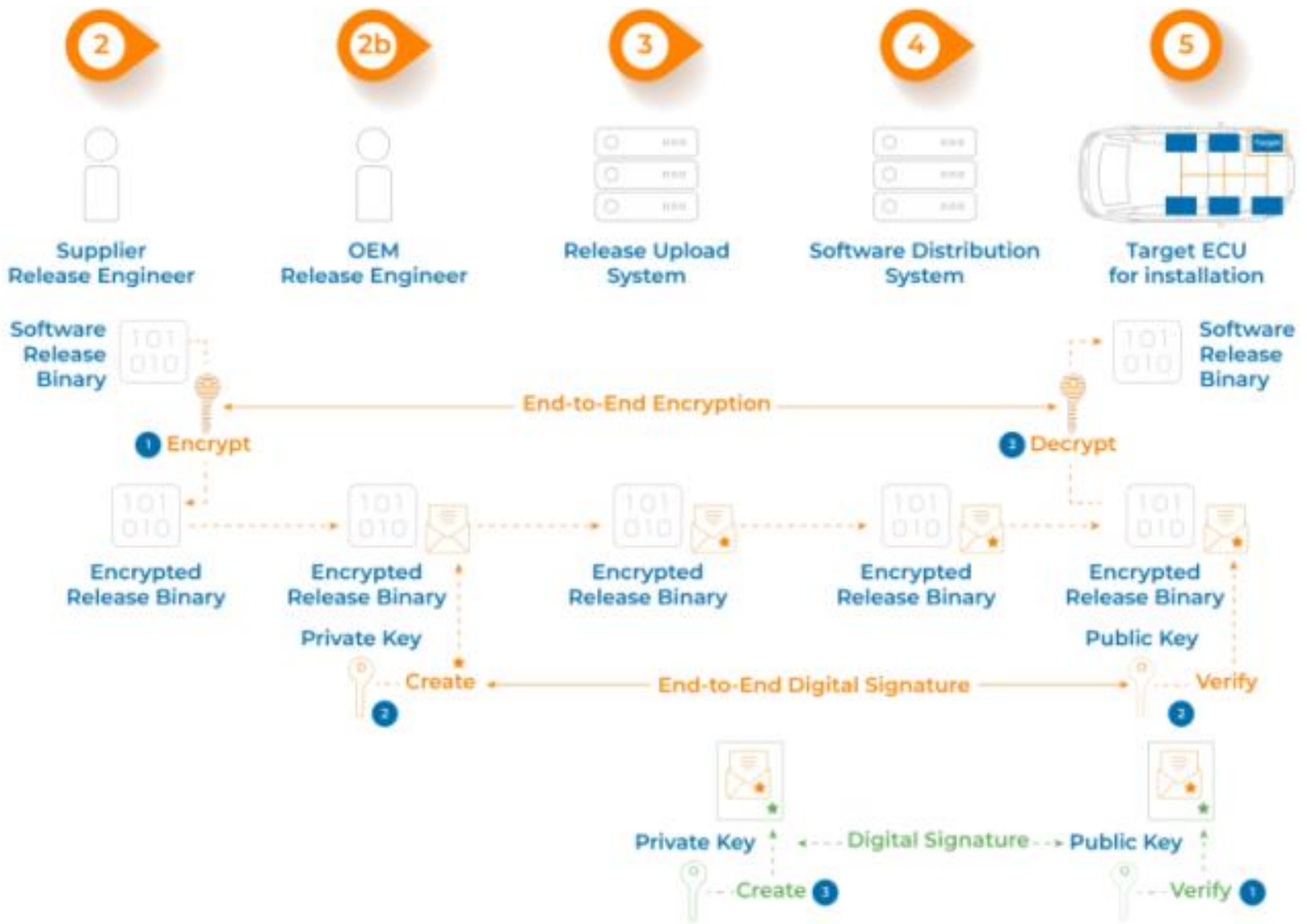

**Fig 8: End-To-End Digital Signature over Software Release Binary As Well As Its Metadata [37]**

The literature recommends that SOTIF is required to handle the natural uncertainty of machine-learning-based perception systems.

### *2.5. Software Update Governance/Cybersecurity.*

With the increasing level of connectedness and software-intensiveness of the ADAS systems, cybersecurity has become a key issue of research. A number of the research papers examine the threat vectors against in-vehicle networks, sensors, and communication interfaces and point out possible safety consequences of the cyberattacks [38].

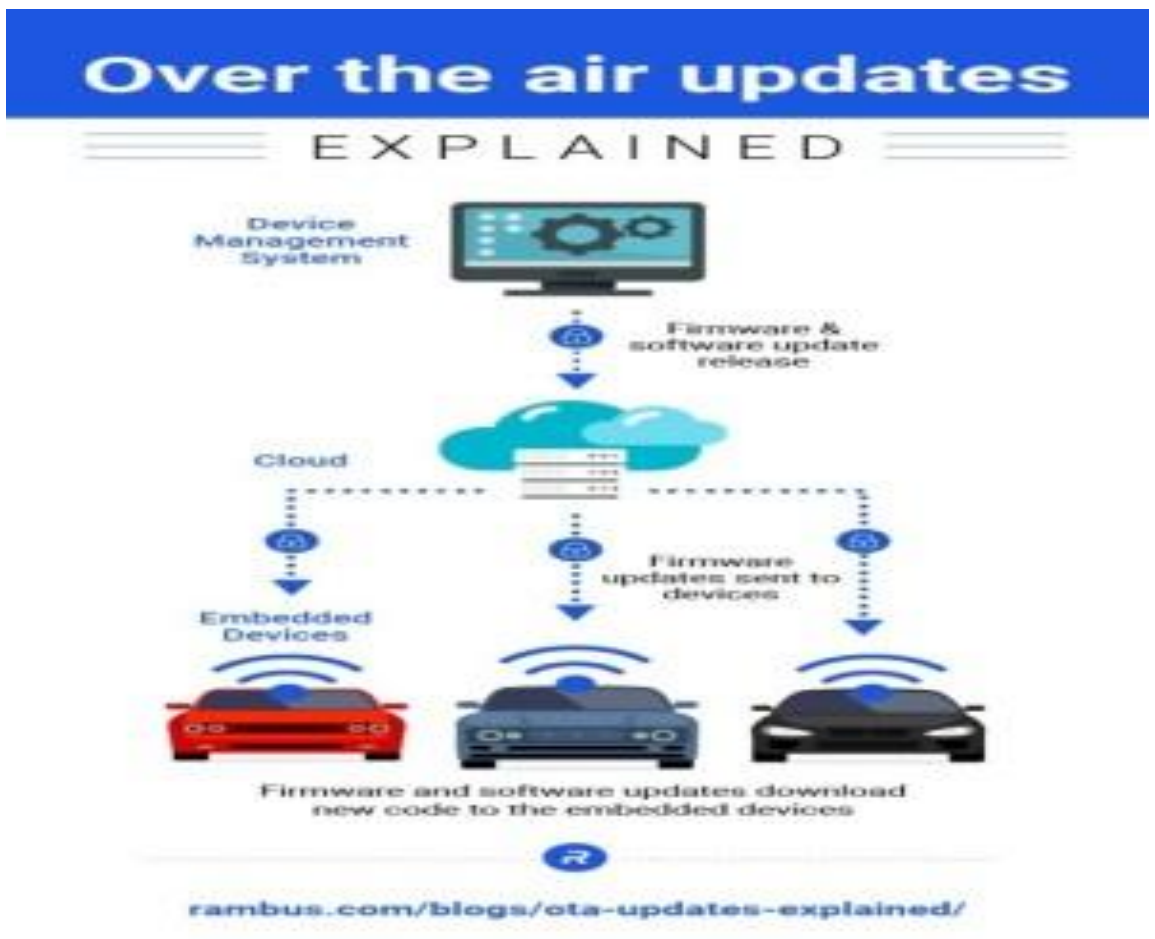

**Fig 9: OTA in Automotive [39]**

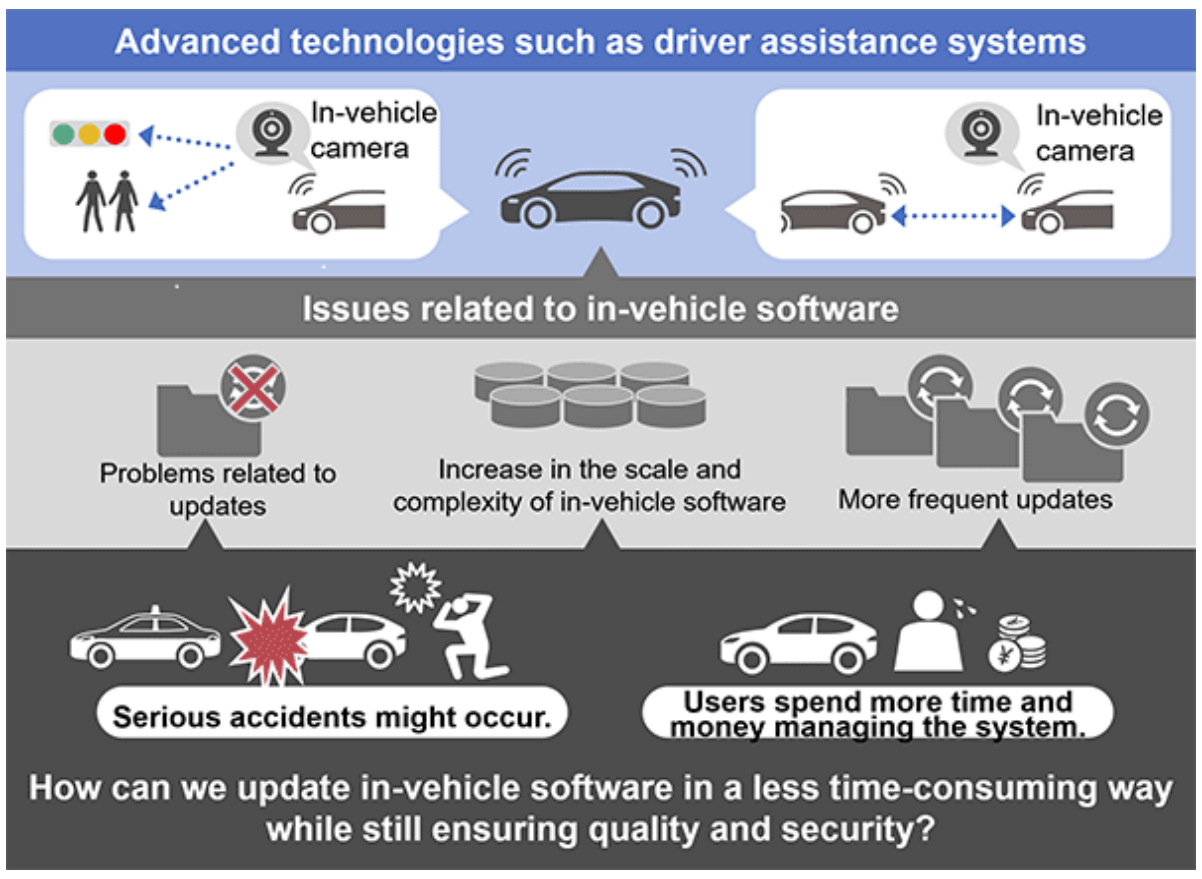

**Fig 10: Automatic update of in-vehicle software [40]**

The frameworks of automotive cybersecurity prioritize the threat analysis and risk evaluation as the leading practices. Another significant concern of recent literature is OTA software updates. Researchers admit that OTA is a potent tool to implement ADAS improvements and security patches and emphasize that inappropriate updates management can create additional risks [41]. Research emphasizes on the need to have secure update systems, traceability of versions and rollback techniques to maintain safety and regulatory conformance [42]. The process of validation, testing, and simulation will take place in this phase. Validation is another issue that is the most difficult to solve in ADAS development. Practical testing is not adequate as it is too costly, time-consuming, and safety-critical events are not frequent. Therefore, scenarios-based testing, simulation, and synthetic data generation are becoming increasingly recommended in the literature [43]. With simulation platforms, it will be possible to systematically test the performance of the ADAS in a large variety of driving conditions, including some infrequent and dangerous situations that are hard to replicate in real traffic [44]. Researchers however warn that fidelity in simulation and coverage of scenarios should be handled with care so as to guarantee meaningful validation results. (See Fig. 4.)

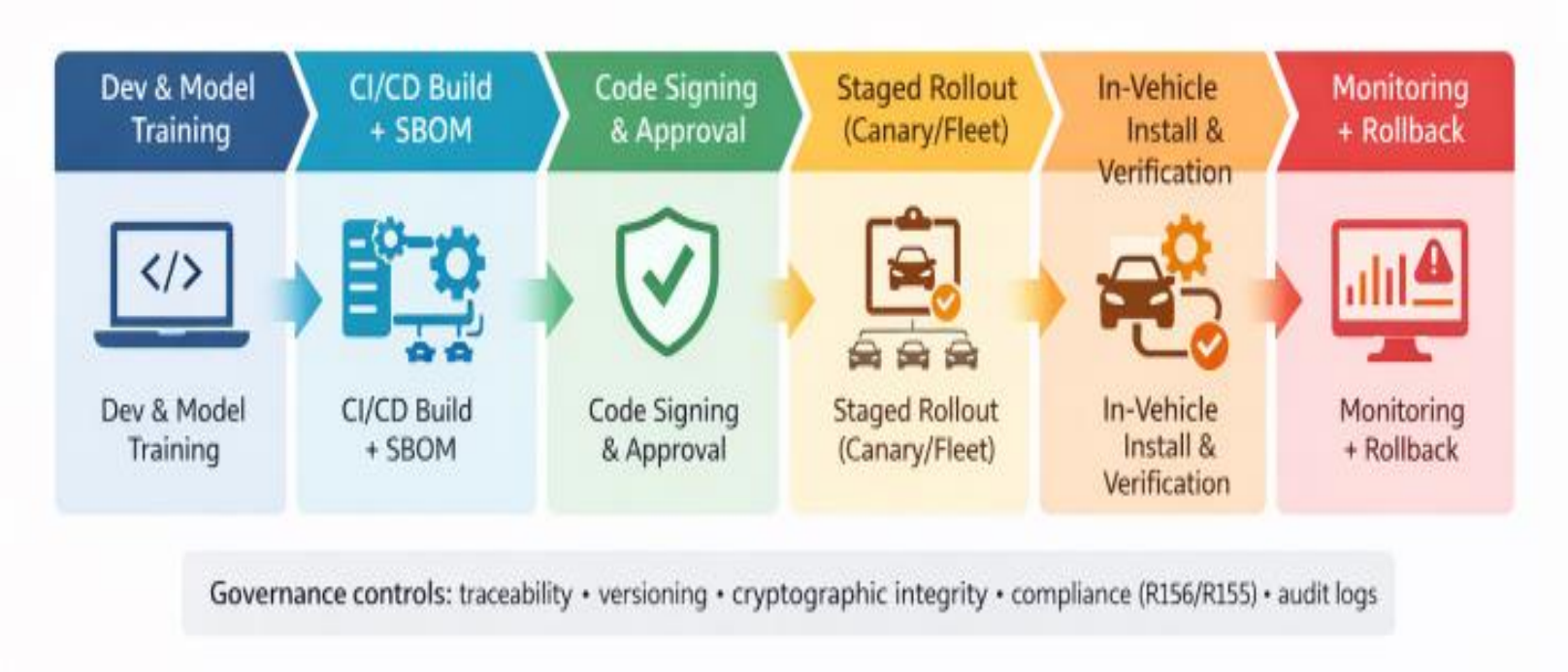

**Fig 11: OTA software updates lifecycle governance for ADAS (traceability, signing, staged rollout, monitoring, and rollback)**

### *2.6. Software Update Governance/Cybersecurity*

The analyzed literature shows that there is a significant advancement in the domain of ADAS perception, learning-based architectures, safety frameworks, and validation methods. Nonetheless, there are still loopholes in the aspects of uniting these advances into a unified, lifecycle-based framework of ADAS development that would satisfy the requirements of technical performance, human factors, safety assurance, and cybersecurity. The given gap is the reason why the methodology that is offered in the following section will provide an opportunity to analyze the existing tendencies and issues within the domain of ADAS systematically.

## 3. Methodology

The research has a structured, qualitative-analytical approach to investigate the existing trends and issues in the field of Advanced Driver Assistance Systems (ADAS). Considering the interdisciplinary nature of ADAS, i.e., an ensemble of perception algorithms, embedded systems, safety engineering, cybersecurity, and human factors, the methodology is aimed to synthesize the existing knowledge in a systematic manner, as well as to find some practical gaps that would be applicable to real-world deployment.

### *3.1. Research Design*

The study is founded on an analytical framework systematically based on literature and trend and challenge classification. Instead of suggesting a new algorithm or experimental prototype, the task is to synthesize and critically assess the recent developments in ADAS so as to offer an integrative view that can be used in an academic dissemination at Google Scholar scale.

***The research is based on three fundamental steps:***

- The study is founded on an analytical framework system Literature recognition and sifting.
- Trend grouping in both technical and non-technical aspects.
- Challenge mapping through the prisms of safety, security, and human-centricity.

The proposed approach is consistent with previous ADAS survey methodologies but adds features of explicit and systematic consideration of regulation and lifecycle issues [45], [46].

The selection criteria of literature used in this study were as follows:

Peer-reviewed journals, conference proceedings, and official technical standards on the topic of ADAS were searched to select the relevant literature. Academic databases like IEEE Xplore, Science Direct, SpringerLink and Google scholar were used in identifying sources.

The conditions of inclusion were set as follows:

- Articles published between 2018 and 2025, making them relevant to current trends in ADAS..
- Direct ADAS perception relevance, sensor fusion relevance, driver monitoring relevance, safety relevance, cybersecurity relevance, or validation relevance.
- International standards, reputable conference papers and peer-reviewed journal articles.
- The exclusion criteria were non-technical opinion articles, white papers aimed at marketing, and studies that were not related to the road vehicle assistance systems. Such a methodological rigor and technical relevance were guaranteed by this filtering.

### *3.2. Trend Identification Framework*

The chosen literature was examined with the help of the thematic classification method in order to determine powerful tendencies within the ADAS sphere. The identification of trends was made in five categories:

- Perception and sensor fusion technology.
- Architecture based on learning and AI.
- Software-defined and electronic vehicle architecture.
- Human machine interaction and driver monitoring.
- Integration of regulatory, safety and cybersecurity.

The categories were rated according to how common they were in the literature, their level of maturity and their applicability to the existing production ADAS platforms. The framework made it possible to comparatively organize studies across various studies and minimize subjectivity in trend identification [47].The challenge analysis approach is also based on the premise that every problem can be solved by approaching it in a comprehensive manner. The challenge analysis approach is also founded on the fact that all problems can be addressed using the determination to approach the problem in a holistic manner A risk-based assessment model was employed to analyze challenges based on aspects of the restriction of the ADAS in terms of reliability, scalability, and safety assurance.

The following challenges were identified and plotted on four dimensions:

- Technical constraints such as sensor degradation, uncertainty of perception and computing.
- Complexity of validation and testing, especially of rare and long-tail cases.
- Functional inadequacies and cyber threats as a part of safety and cybersecurity risk.
- Anthropocentric problems, including over-reliance of drivers, misuse, and calibration of trust.

This multidimensional mapping has a correspondence to SOTIF-oriented safety thinking in which the hazards are not confined to the system failures but to performance constraints within the conditions of the expected operating scenarios [48]. The analytical synthesis method theorizes that the new product will be a high-end technology enhancing the lives of prospective customers. The analytical synthesis method is based on the theory that the new product will be a high-end technology that will improve the lives of potential customers. A cross-comparative synthesis was carried out after trend and challenge identification. Results across various streams of literature were combined to determine interdependencies such as the way in which learning-based perception generates more validation complexity, or the effect of OTA updates on cybersecurity and safety governance. Instead of quantitative meta-analysis, which is restricted by the unequal evaluation measures of studies in different studies, synthesis gives emphasis on conceptual consistency, convergence of results, as well as the implications or implication. This strategy works best in new areas like ADAS, where no benchmarks and data sets are yet standardized [49].

### *3.3. Methodological Weaknesses*

This methodology is comprehensive, but has several limitations. The research is based on the published resources, and it does not incorporate proprietary industrial data, which might restrict an understanding of internal validation practices. Besides, the qualitative nature of the analysis lacks the performance comparison in numbers. Nevertheless, these restrictions also align with the aim of the study to have a high level of integrative knowledge of the trends and challenges of ADAS.

## 4. Results

The findings of this research are arranged based on the categories of the trend and challenges outlined in the methodology. The review shows there is a general agreement in the literature on key trends in technology in ADAS, and the highlights of the technology issues that are yet to be fully addressed despite the fast-paced innovation.

### *4.1. Recognized Technology Trends of ADAS*

The literature review proves that AI-based perception and sensor fusion are currently the trend of the most prevalent trend in the field of ADAS. Over fifty percent of the evaluated articles highlight deep-learning based vision systems and multimodal fusion as the essential facilitators of the contemporary ADAS performance [3], [5], [7]. Camera-radar integration becomes the most commonly used layout in production-related studies whereas LiDAR-enabled perception is mentioned to be discussed in terms of experimental or premium-system setup. The other trend that is more noticeable is the shift towards software-defined and centralized vehicle architectures. The outcomes show that there is a sharp movement to non-distributed ECU-based designs towards domain and zonal controllers able to perform tasks of perception, fusion, and control on common high-performance platforms [10]. Such a supported architecture consolidation helps in scaling, minimizing system latency, and efficient deployment of OTA update. Bird-Eye View (BEV) perception and transformer-based models are also the trends that are growing quickly and are discussed in the analysis. The research always demonstrates higher robustness and awareness of the context during environment modeling and risk assessment when BEV representations are employed to model the environment [9]. Such methods are becoming feasible despite their high-computational cost as increasingly sophisticated automotive-grade accelerators are available.

**Table 2: ADAS Trends and Related Problems**

| Trend | Associated Challenge |
| --- | --- |
| AI-based perception | Validation complexity |
| BEV representation | High compute demand |
| OTA updates | Cybersecurity risks |
| DMS integration | Driver acceptance |

### *4.2. Findings of Safety, Validation and Cybersecurity*

The findings reveal an increased focus on SOTIF-based risk management in terms of safety. A great deal of current literature suggests that functional inadequacies, as opposed to component failure, are the common cause of ADAS safety hazard [14]. Scenario-based analysis and performance limitation evaluation are mentioned multiple times as the crucial methods of defining the unknown unsafe conditions. The findings of validation suggest that simulation and scenario-based testing are now taken as complements to the real world testing. It has always been reported in the literature that physical road testing cannot give adequate coverage of rare and dangerous situations in cost and time realistic terms [43]. There are however still concerns on the simulation fidelity and completeness of the scenarios. The outcomes of cybersecurity show that there is growing awareness of software and connectivity risks in ADAS platforms. Research points at the vulnerabilities posed by connection to the vehicle, sensor interface, and OTA update pipelines, and the necessity to perform cybersecurity engineering throughout the ADAS lifecycle [16], [38].

### *4.3. Operational and Human Factor issues*

The findings also confirm the fact that human-machine interaction is a serious problem. In several reports, drivers often misinterpret ADAS capabilities and limitations and use over-reliance or misuse [27]. Monitoring systems that track the driver are hence cited as a major mitigation measure but still this measure will only be effective in case such systems are accurate and accepted by the user. Generally, the findings indicate that though ADAS technologies are evolving at a high pace, issues on safety assurance, scalability of validation, cybersecurity as well as driver behavior are still limiting effective implementation.

## 5. Discussion

The findings indicate that technical innovation alone is insufficient to guarantee ADAS safety. Effective deployment requires integrated consideration of AI performance, safety assurance, cybersecurity governance, validation scalability, and human factors. Software-defined vehicle architectures provide a foundation for such integration. The findings in the foregoing section assist in offering valuable understanding into the development of the ADAS domain and the areas of essential constraints. The present discussion understands those findings within the framework of system design, safety assurance, and deployment strategy, but it specifically focuses on the consequences of the findings to the industry practitioners and researchers.

### *5.1. Implications of AI-Based ADAS Architectures*

The growing trend towards deep learning as well as AI-based perception frameworks is a paradigm shift in the development of ADAS. Although learning-based systems have shown great improvement over traditional rule-based techniques in complicated settings, in some ways, it also creates an aspect of uncertainty that becomes very difficult to measure, using classical automotive verification techniques [9]. This paradigm shift questions the accepted development processes that were initially developed to be deterministic. Consequently, the work of engineering teams in the field of ADAS should be centered around probabilistic performance indicators, continuous monitoring, and improvement cycles grounded in data, so that safety and reliability could be ensured. Moreover, the trend of BEV representations and transformer-based model identifies a compromise between robustness and the cost of computation. However, despite enhancing the contextual insight and congruency of decisions, these models need to be optimized with care on automotive grade hardware to address the concepts of latency, power and thermal limits [50]. The significance of co-design in the future of ADAS systems related to algorithm and hardware platforms can be highlighted by this trade-off.

### *5.2. Safety Assurance of the Beyond Traditional Functional Safety*

Among the most important implication of the findings, the increasing inadequacy of conventional functional safety frameworks applied separately should be identified. These findings substantiate the idea that numerous hazards in ADAS are due to functional deficiencies and not hardware or software errors, which is why SOTIF-specific safety procedures are important [3]. This would in practice need to identify unsafe scenarios in a systematic way which include any rare edge cases that might not be found in normal testing. The inclusion of SOTIF in the lifecycle of the ADAS also implies establishment of greater amounts of traceability between requirements, scenarios, test cases and performance measurements. This is a cultural and organizational change to most automotive development teams since the safety assurance is now a continuous process but not a milestone reached at stages [31]. Any lack of this attitude can lead to systems that are operationally susceptible although technically made to meet functional safety standards.

### *5.3. Data problems and Validation*

As can be seen in discussion of validation, there is a fundamental conflict in the development of ADAS: the exhaustive coverage of scenarios or realistic limits on time and cost of testing. Scenario-based testing and simulation are becoming more and more needed, however, the validity of models and relevance of the generated scenarios determine their quality [44]. Excessive use of synthetic conditions that are not well grounded on actual data can give false assurance on the performance of the system. Also, the issue of dataset bias and long-tail risk are yet to be resolved. Most of the existing ADAS perception models are trained using datasets that lack the representation of infrequent or area-specific driving scenarios, which hinders generalization [51]. To resolve this challenge, the methods of global data collection, adaptive learning pipelines, and performance degradation post-implementation identification mechanisms are necessary.

### *5.4. Humans and Operational (Human) factors*

The human factor findings indicate the fact that technology is not a sufficient factor to ensure the safety. Disagreement between driver expectations and the capabilities of ADAS remains one of the biggest sources of risk [27]. The driver monitoring systems offer a partial solution to it, and its efficiency relies on proper detection and proper intervention strategy and acceptance by the users. In the operational sense, such findings indicate that ADAS needs to be structured as a collaborative system as opposed to an independent alternative. Clarity of the system limits, an easy-to-use human-machine interface, and the same feedback behavior are critical to ensuring the adequate engagement of drivers. Such aspects should not be overlooked and they can defeat the safety gains provided by the technical improvements.

### *5.5. Strategic prospectus of ADAS Development*

Overall, the discussion suggests that the future success of ADAS is going to be based on the holistic system design. Technical innovation has to be closely connected with safety assurance, governance of cybersecurity, scalability of the validation, and the human-centered design. Those organizations that consider them as separate silos cannot expect to have strong and credible deployment of ADAS.

## 6. Conclusion

AI-driven Adaptive Driving Assistance Systems(ADAS) in software-defined vehicles offer significant safety and efficiency benefits but introduce new challenges. A holistic, lifecycle-oriented approach that combines advanced perception, rigorous safety frameworks, secure software governance, and human-centered design is essential for building trustworthy ADAS platforms. ADAS have established a new reality in the realm of modern car technology, as the most ubiquitous type of smart car technology presently in development. Located on the border of the fully manual driving and the increased levels of automation, ADAS is essential to contribute to the road safety, increase the driving comfort and decrease the workload of drivers. This paper has discussed the trends and challenges that are defining the ADAS field in view of the recent scholarly writings, industry trends, and changes in regulatory regulations. The discussion shows that the ADAS domain is being radically transformed into AI-focused, perception-oriented architectures. State-of-the-art ADAS systems are now based on deep learning-based vision systems, multimodal sensor fusion, and Bird’s-Eye View (BEV) representations. Such methods allow better understanding of the scene and strong performance in complicated traffic scenes, especially in comparison with the previous rule-based systems. Meanwhile, centralized and software-defined vehicle designs have been developed as enabling technologies that enable scalability in computational tasks and incessant improvement of performance via over-the-air (OTA) updates.

Even with such innovations, the paper points out that a lot of issues have not been solved. The restricted performance of sensors in poor environments, long-tail scenario maintenance, bias of data sets and computational bottlenecks remain to curtail consistent ADAS performer. Additionally, the increasing use of machine learning brings with it uncertainties that cannot be completely resolved by the use of conventional deterministic verification techniques. Such difficulties justify the need to have sophisticated validation methods such as large scale simulation, scenario testing and continuous post deployment monitoring. Safety wise, the results prove that the traditional functional safety models are not appropriate to ADAS systems. The hazards associated with functional restrictions and not component failures must be clearly tackled under Safety of the Intended Functionality (SOTIF) procedures. The introduction of SOTIF into the ADAS lifecycle is a paradigm shift to the concept of performance-based and scenario-driven safety assurance. Simultaneously, the establishment of greater vehicle connectivity and OTA potentials raise cybersecurity and software governance to the first-order effect since cyber vulnerabilities may impact directly on safety-critical ADAS functions. ADAS is also complicated by human factors. Over-reliance on drivers, abuse and inadequate understanding of system capabilities continue to be a constant threat especially to systems that are at partial automation levels. Technical innovation is thus highly complemented by driver monitoring systems and enhanced human to machine interfaces, which makes the need to pull together the interaction model between human drivers and the assistant system. To sum up, the future success of ADAS relies on a comprehensive approach to the development, which will involve implementing advanced perception technologies along with resilient safety assurance, scalable validation, cybersecurity management, and human-focused design. These interrelated issues will be important to focus on to achieve maximum safety potential of the ADAS and build a trustworthy base on the further automation of vehicles.